\documentclass[pdflatex,sn-mathphys-num]{sn-jnl}

\usepackage{geometry}
\usepackage{graphicx}%
\usepackage{multirow}%
\usepackage{amsmath,amssymb,amsfonts}%
\usepackage{amsthm}%
\usepackage{mathrsfs}%
\usepackage[title]{appendix}%
\usepackage{xcolor}%
\usepackage{textcomp}%
\usepackage{manyfoot}%
\usepackage{booktabs}%
\usepackage{algorithm}%
\usepackage{algorithmicx}%
\usepackage{algpseudocode}%
\usepackage{listings}%

\theoremstyle{thmstyleone}%
\theoremstyle{thmstyletwo}%

\theoremstyle{thmstylethree}%

\begin{document}

\title[Article Title]{\textbf{Chiral brightness enhancement of circularly polarized luminescence by silicon metasurfaces}}

\author[1,2]{\fnm{Tom T. C.} \sur{Sistermans}}
\author[3]{\fnm{Artemijs} \sur{Krimovs}}
\author[3]{\fnm{Robert} \sur{Pal}}
\author*[1,2]{\fnm{Alberto G.} \sur{Curto}}\email{Alberto.Curto@UGent.be}

\affil[1]{\orgdiv{Photonics Research Group}, \orgname{Ghent University-imec}, \orgaddress{ \city{Ghent}, \country{Belgium}}}
\affil[2]{\orgdiv{
Center for Nano- and Biophotonics}, \orgname{Ghent University}, \orgaddress{ \city{Ghent}, \country{Belgium}}}

\affil[3]{\orgdiv{Advanced CPL Research Centre, Department of Chemistry}, \orgname{Durham University}, \orgaddress{ \city{Durham}, \country{United Kingdom}}}




        \abstract{Reliable discrimination of molecular chirality is essential in biochemistry and pharmaceutical analysis, yet conventional chiroptical absorption methods suffer from low sensitivity, limiting their use to large molecular volumes and concentrations. Circularly polarized luminescence offers a potentially more sensitive route, but suffers from weak signals and low polarization contrast. Here, we show that achiral silicon metasurfaces can enhance the detected chiral brightness of chiral europium complexes: judiciously designed structures yield a 5.5-fold increase for chiral molecules in thin films, whereas others increase the emission intensity while strongly suppressing the dissymmetry factor. We measure circularly polarized luminescence with a full-Stokes polarimetric microscope with dual photoelastic modulators and polarization waveform analysis using time-tagged single-photon detection. This approach identifies linear-polarization artifacts stemming from metasurface imperfections. Polarization-resolved back-focal-plane imaging reveals that the highest chiral brightness is achieved by directing emission into a narrow angular cone, avoiding the strong extrinsic circular polarization induced by the metasurfaces at higher angles and isolating the intrinsic molecular response for robust chiral discrimination.
        These findings pave the way for more sensitive luminescence-based chiral sensing of nanoscopic analyte volumes while establishing an artifact-aware methodology applicable across other nanophotonic chiral sensing modalities.
}   


\maketitle

\section*{Introduction}

Chirality is a core concept in biochemistry as molecules with identical chemical composition but opposite handedness, known as enantiomers, can exhibit different biological behavior. This distinction is particularly important in pharmaceutical development, where the efficacy and safety of a drug can depend strongly on its molecular handedness~\cite{chiral_drugs}. Reliable discrimination between enantiomers is therefore essential in biochemical analysis to understand molecular function and ensure the purity and quality of chiral compounds. Circular dichroism (CD) probes molecular chirality through the differential absorption of left- and right-handed circularly polarized light. For most chiral molecules, the corresponding dissymmetry factors are below $10^{-3}$ and often orders of magnitude smaller~\cite{small_g_CD}. In addition, weak absorption in small analyte volumes or at low concentrations further reduces the measurable differential absorption, making this vanishing signal increasingly difficult to detect\cite{book_low_CD_signal,small_volume_chiral_sensing_cancer}. This bottleneck limits the sensitivity of CD measurements, impeding chiral microscopy and the detection of single chiral nanoparticles and molecules of biomedical relevance.

Luminescence-based chiroptical techniques, such as circularly polarized luminescence (CPL) and fluorescence-detected CD, can overcome some of the sensitivity limitations of absorption-based measurements~\cite{feldmann_CPL_review,Di_bari_CPL_method,Cheshnovsky_single_particle_CPL,CPL_security_applicaton}. In CPL, the analyte is optically excited and the handedness of the emitted photoluminescence is analyzed through the luminescence dissymmetry factor $g_\mathrm{lum}=2\frac{I_\mathrm{L}-I_\mathrm{R}}{I_\mathrm{L}+I_\mathrm{R}}$, where $I_\mathrm{L}$ and $I_\mathrm{R}$ denote the intensities of left- and right-handed circularly polarized emission, respectively. Because the excitation and emission wavelengths are spectrally separated, background contributions can be effectively suppressed. CPL has already enabled the determination of handedness at the level of individual chiral nanocrystals~\cite{Cheshnovsky_single_particle_CPL}, highlighting its potential to drive nanoscale chiral detection towards single biomolecules. In practice, however, detectability depends not only on $g_\mathrm{lum}$ but also on the photoluminescence intensity. The combination of these two properties determines the chiral brightness, a measure of the CPL signal~\cite{chiral_brightness_intro,CPL_security_applicaton}. Weak photoluminescence therefore limits the detected chiral brightness and hinders the detection of small quantities of chiral analytes.

Nanophotonic structures offer a route to increase chiral sensitivity through enhanced light-matter interactions~\cite{Sensing_applications_review}. They could also be tailored for improving chiral brightness beyond its intrinsic value. Plasmonic nanostructures can strongly enhance photoluminescence and have enabled the detection of single achiral molecules~\cite{single_molecule_PL_plasmon_1, single_molecule_PL_plasmon_2}. However, enhancing chiral brightness requires not only stronger emission but also maintaining or even increasing the circular polarization contrast, which benefits from simultaneous control over electric and magnetic fields.
High-index dielectric nanostructures are particularly attractive because they support low-loss Mie resonances with both electric- and magnetic-dipole character, whose relative strengths, phases, and orientations can be tailored for chiral light-matter interactions~\cite{Kuznetsov_Mie_res, Helicity_Preserving, chirality_transfer}. Consequently, dielectric nanoresonators have been shown to enhance absorption-based CD and fluorescence-detected CD, and to induce CD away from molecular absorption bands through chirality transfer processes~\cite{ershad_chiral_sensing, dionne_FDCD, quidant_dielectric_chiral_sensing, chirality_transfer, hiroshi_chirality_transfer}.
Dielectric metasurfaces have also enhanced photoluminescence intensity alone from achiral emitters of electric and magnetic dipole characters~\cite{Staude_manipulating_pol,magnetic_nano_ant_Paz, PL_enh_dielectric_metasurface, Silicon_array_thin_film_enh, directional_emission_with_BFP, murai2020enhanced, Staude_disk_array_int}.
For chiral emitters, the simultaneous enhancement of photoluminescence and circular polarization has recently been proposed theoretically as a route toward single-molecule chiral sensing~\cite{Ershad_boostingfluorescence}. Yet, experimentally enhancing the chiral brightness of chiral molecules with metasurfaces without compromising their circular polarization contrast remains a challenge.

Here, we demonstrate that crystalline silicon metasurfaces can enhance the chiral brightness of chiral molecular emitters. By tuning the metasurface geometry, we identify structures that simultaneously enhance the detected photoluminescence intensity and preserve or slightly enhance the circular polarization contrast, leading to a substantial increase in chiral brightness. In contrast, other geometries provide strong photoluminescence enhancement while reducing the degree of circular polarization, illustrating that intensity enhancement alone is not sufficient for CPL-based sensing. Polarization modulation and photon time-tagging allow us to detect chiral molecular thin films over microscopic areas and perform Stokes polarimetry to assess potential polarization artifacts introduced by metasurface imperfections. Polarization-resolved back-focal-plane imaging and lifetime measurements further reveal the mechanisms underlying the observed enhancement, dominated by directional emission that helps isolate intrinsic molecular CPL from extrinsic circular polarization generated by the metasurfaces.
Together, these results establish dielectric metasurfaces as a promising platform for sensitive and reliable CPL-based chiral detection.

\section*{Nanophotonic enhancement of chiral brightness}

The sensitivity of CPL depends on both the emitted photoluminescence intensity and its circular polarization contrast. A useful figure of merit that captures the signal-to-noise ratio achievable in CPL is the intrinsic chiral brightness~\cite{chiral_brightness_intro,CPL_security_applicaton}, $B_{0}=\epsilon_{\mathrm{exc}} \Phi_0 \frac{|g_{\mathrm{lum},0}|}{2}$, where $\epsilon_{\mathrm{exc}}$ is the molar extinction coefficient at the excitation wavelength, $\Phi_0$ the intrinsic photoluminescence quantum yield, and $g_{\mathrm{lum},0}$ the intrinsic luminescence dissymmetry factor.

Nanophotonic structures can increase the detected chiral brightness through two complementary mechanisms: they can enhance the total emission and its circular polarization. An increase in photoluminescence can be achieved by enhancing the local excitation field and thereby the excitation rate, by redirecting emission to improve collection efficiency, and by increasing the radiative decay rate through the Purcell effect to improve the quantum yield~\cite{purcell_dielectric}.
The circular polarization contrast can also be enhanced through superchiral near fields, as demonstrated in the absorption step of fluorescence-detected CD ~\cite{cohen_super_chiral_light, dionne_FDCD}. In CPL, nanophotonic resonances can similarly enhance the circular polarization of emitted light~\cite{si_spheres, okamoto_chiral_structures_CPL}. The detected chiral brightness can therefore be written as:

\begin{equation}
    B
=
\eta_{\mathrm{exc}}\,
\eta_{\mathrm{dir}}\,
\eta_{\mathrm{QY}}\,
\eta_{\mathrm{pol}}\,
B_{0},
\end{equation}
where $\eta_{\mathrm{exc}}$ is the excitation enhancement, $\eta_{\mathrm{dir}}$ the collection-efficiency enhancement, $\eta_{\mathrm{QY}}$ is the enhancement in quantum yield associated with the Purcell effect, and $\eta_{\mathrm{pol}}$ is the enhancement of the detected degree of circular polarization. The enhancement factors depend on the position and orientation of the emitter. For a spatially distributed ensemble of emitters, the relevant figure of merit is the chiral-brightness enhancement averaged over emitter positions and orientations, rather than its maximum value. Accordingly, our metasurface design targets ensemble-averaged CPL enhancement for thin films containing chiral molecules.

\begin{figure}[!t]
    \centering
    \includegraphics[width=0.9\linewidth]{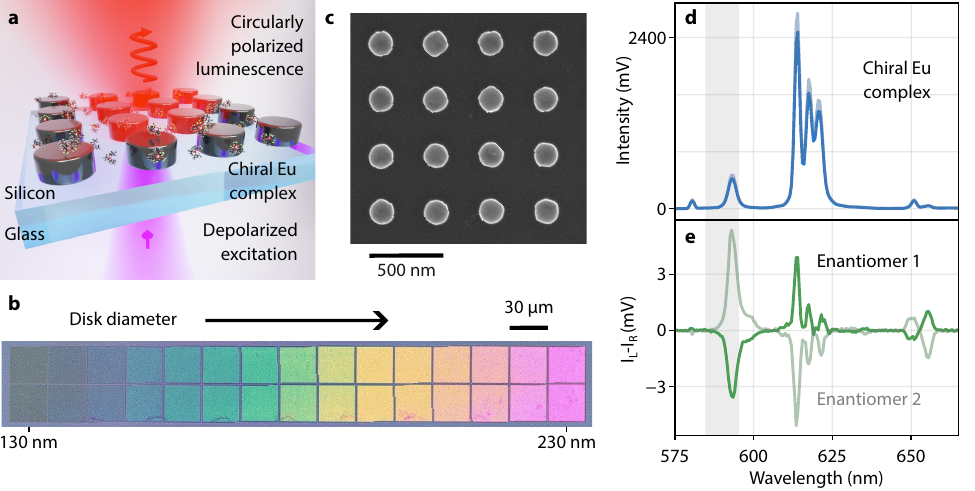}
    \caption{\textbf{Metasurfaces for chiral emitters.}
    (a) Schematic of a silicon metasurface coated with chiral emitters. (b) Optical reflection micrograph of the fabricated metasurfaces with varying disk diameter across subarrays. (c) Scanning electron micrograph of a representative nanodisk array. 
    (d) Photoluminescence spectrum of the chiral europium complexes. A gray band indicates the spectral window around the 595~nm emission line ($^5D_0\rightarrow{}^7F_1$) used for most measurements. (e) Corresponding circularly polarized luminescence difference spectrum, $I_L-I_R$, showing line-dependent sign changes between the europium transitions.}
    \label{fig:1}
\end{figure}

Our metasurfaces consist of square-lattice arrays of crystalline silicon disks. Collective lattice modes can produce spatially extended resonant fields, making them attractive for enhancing the response of molecular ensembles rather than only those located at hotspots~\cite{mode_volume_si_array}.
Our metasurfaces lie on a 150-$\mu$m-thick glass substrate suitable for measurements in transmission and are coated with a 250-nm-thick polymer film containing the chiral analyte (see Methods for fabrication).
They support Mie-type resonances that give rise to vivid colors (Figure~\ref{fig:1}b), which are tuned by increasing the disk diameter (see Figure~\ref{fig:1}c for a representative scanning electron micrograph and Supplementary Section~S1 for reflection spectra for the full disk-diameter series).

As a model chiral emitter, we employ a chiral europium macrocyclic complex previously reported as Eu-L1~\cite{Pal_emitters}. This emitter exhibits narrow photoluminescence lines with comparatively large luminescence dissymmetry factors (Figure~\ref{fig:1}d-e), enabling reliable $g_\mathrm{lum}$ measurements and helping distinguish intrinsic molecular chirality from possible polarization artifacts introduced by the measurement setup or the metasurface. The individual europium emission lines exhibit different dissymmetry factors, including sign changes between transitions. We focus primarily on the emission line at 595~nm, selected using an optical bandpass filter indicated by the gray region in the spectrum. Excitation is performed with a laser at 407~nm from the substrate side, while the photoluminescence is collected from the air side (Figure~\ref{fig:1}a). This transmission configuration eliminates the need for a beam splitter or dichroic mirror required in reflection geometry, avoiding their associated polarization artifacts~\cite{cohen_dichoric}.

\begin{figure}[!t]
    \centering
    \includegraphics[width=\linewidth]{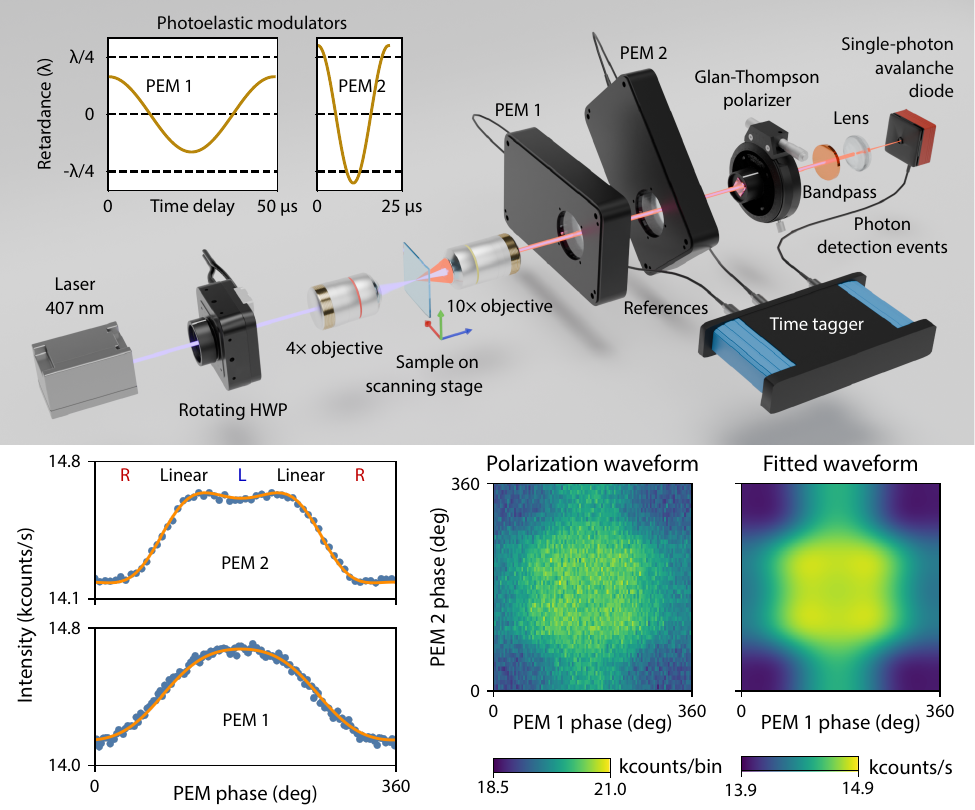}
    \caption{\textbf{Full-Stokes photoluminescence polarimetry with polarization waveform analysis.}
   Polarization-modulated microscope with an excitation laser at 407~nm passing through a half-wave plate (HWP) in a continuously rotating motorized mount to produce scrambled polarization. The excitation and collection objectives focus the laser and collect the emitted light from a sample mounted on a motorized XYZ stage. The collected photons pass through two photoelastic modulators (PEMs) with their fast axes at $45^{\circ}$. These dual PEMs modulate the polarization state through a sinusoidal time dependence of their respective retardances, which is then analyzed by a polarizer with its transmission axis rotated by $22.5^{\circ}$ relative to the PEM axes. A bandpass filter blocks the laser and selects the desired emission peak. A lens focuses light onto a single-photon avalanche diode, producing an electronic pulse for each detected photon. These pulses are time-tagged relative to the PEM reference signals to construct a two-dimensional polarization waveform as a function of the phases of both PEMs. For illustration, one-dimensional waveforms are obtained by averaging the same dataset over one PEM axis. The example waveforms correspond to a reference Eu-L1 film on glass without metasurfaces.}
    \label{fig:2}
\end{figure}

\section*{Results}

\subsection*{Full-Stokes polarimetric microscopy of chiral emission}

Reliable CPL measurements require identifying and quantifying polarization artifacts, since linear polarization can generate spurious CPL signals~\cite{Di_bari_CPL_method}. This concern is particularly relevant for nanophotonic structures, whose fabrication imperfections may introduce unintended polarization effects. We therefore use a full-Stokes polarimetric microscope based on dual photoelastic modulators (PEMs) combined with polarization waveform analysis (Figure~\ref{fig:2}). We excite the sample with polarization-scrambled light generated by a continuously rotating half-wave plate to suppress molecular photoselection effects created by the linear polarization of the laser~\cite{book_fluorescence_spec, TinocoPhotoselectionCPL}, as residual linear polarization contributions to luminescence can otherwise distort the measured $g_\mathrm{lum}$. The polarization of the emitted photoluminescence is then analyzed using two PEMs at distinct modulation frequencies with their fast axes rotated by $45^{\circ}$ relative to each other, followed by a linear polarizer with its axis rotated $22.5^{\circ}$ relative to the PEM axis.

Each PEM introduces a sinusoidally varying retardance that continuously modulates the polarization state. After the linear polarizer, this modulation produces a time-dependent intensity that encodes both circular and linear polarization information across multiple harmonics of the PEM modulation frequencies. Rather than measuring individual harmonics using lock-in detection~\cite{feldmann_CPL_review}, which discards part of the available polarization information, we record the complete intensity modulation using a single-photon detector. Each detected photon is time-tagged together with the reference signals of both PEMs, allowing us to determine the phase and corresponding retardance of each PEM at the time of detection. By binning photon events according to these phases and averaging over many modulation cycles, we reconstruct the intensity as a function of the phases of both PEMs. We refer to this histogram as a polarization waveform.

We retrieve the full Stokes vector of the emitted light by fitting the complete polarization waveform with an analytical model (Supplementary Section~S2), extracting the total intensity, the circular-polarization component, and the magnitude and orientation of any linear polarization. An example of a polarization waveform for a reference Eu-L1 film without a metasurface is shown in Figure~\ref{fig:2}. For clearer comparison, we also display one-dimensional traces by averaging the two-dimensional histogram over the other PEM phase. The agreement between the measured and fitted waveforms confirms that the model accurately captures the polarization modulation and supports the reliable extraction of the Stokes parameters. The linear-polarization components serve as indicators of potential measurement artifacts and facilitate their systematic investigation. By combining full-Stokes analysis with measurements at different sample orientations, we can identify the origin of the observed linear polarization and assess its influence on the measured CPL signal, as discussed in the next section.

\begin{figure}[!t]
    \centering
    \includegraphics[width=\linewidth]{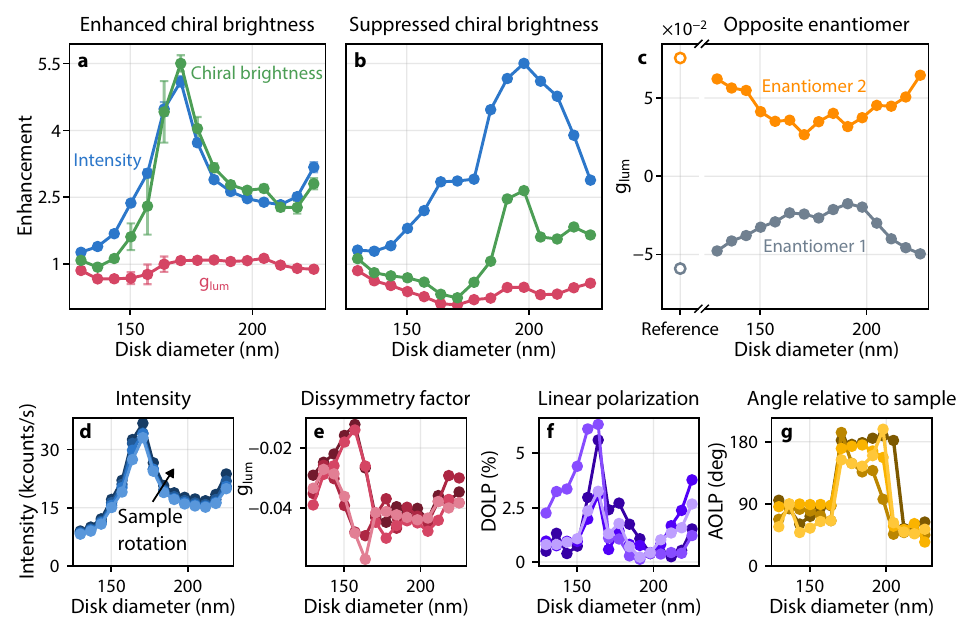}
    \caption{\textbf{Chiral brightness enhancement by resonant metasurfaces.}
    (a) Enhancement of chiral brightness, photoluminescence intensity, and luminescence dissymmetry factor as a function of disk diameter, normalized to a reference film on glass. Error bars obtained from measurements under four sample orientations. The references used for normalization are $(6.76 \pm 0.08)\times10^3$ counts/s for intensity, $134 \pm 3$ counts/s for chiral brightness, and $-0.0396 \pm 0.001$ for $g_\mathrm{lum}$. The disk height is $h=$135~nm and the array pitch is $P=$374~nm. 
    (b) Another metasurface geometry showing suppressed circular polarization despite strong photoluminescence enhancement with $h=$110~nm and $P=$358~nm. 
    (c) $g_\mathrm{lum}$ for opposite enantiomers measured on nominally identical arrays with $h=$110~nm and $P=$374~nm.
    (d-g) Measurements for different orientations of the metasurface in (a), rotated around the optical axis in steps of $45^{\circ}$ from $0$ to $135^{\circ}$ starting from the lightest color: photoluminescence intensity, luminescence dissymmetry factor, degree of linear polarization, and angle of the linear polarization relative to the axis of the sample.
    }
    \label{fig:3}
\end{figure}

\subsection*{Tuning resonances for enhanced chiral brightness}

To maximize chiral brightness, the metasurface resonances can be tuned relative to both the excitation and emission wavelengths by varying the disk diameter, height, and period. For CPL-based sensing, strong photoluminescence enhancement alone is insufficient: the metasurface must also preserve or enhance the circular polarization of the emitted light. Consequently, an optimal metasurface design maximizes the ensemble-averaged chiral brightness through a combination of excitation enhancement, directional emission, and radiative-rate enhancement while sustaining circularly polarized luminescence of molecular origin.
To quantify the metasurface enhancement of chiral brightness, all measurements are normalized to an adjacent reference area consisting of the same emitter-containing polymer film on the glass substrate without nanostructures under identical excitation and detection conditions. The detected chiral-brightness enhancement is therefore
$\frac{B} {B_{\mathrm{ref}}} = \frac{\left|\Delta I\right|} {\left|\Delta I_{\mathrm{ref}}\right|}$,
where $\Delta I=I_{\mathrm{L}}-I_{\mathrm{R}}$.

We find a maximum enhancement in chiral brightness by a factor of $5.5 \pm 0.2$ when sweeping the disk diameter (Figure~\ref{fig:3}a), combining a $5.1 \pm 0.1$ enhancement of the photoluminescence intensity and a modest increase in the degree of circular polarization by $1.08 \pm 0.03$ times compared to the reference film on glass.
The ability to preserve the molecular circular polarization contrast depends strongly on the metasurface parameters. A different metasurface design for which the photoluminescence intensity remains strongly enhanced substantially suppresses the detected circular polarization (Figure~\ref{fig:3}b). As a result, the chiral-brightness enhancement is only modest at its maximum and even drops below unity for some disk diameters that increase intensity. Such a metasurface is therefore less suitable for CPL-based sensing, illustrating that photoluminescence enhancement alone is not a sufficient design criterion. Upon exchange of the molecular enantiomers, the sign of the measured $g_\mathrm{lum}$ reverses (Figure~\ref{fig:3}c), confirming the molecular origin of the CPL signal because metasurface-induced contributions would remain unchanged.

Accurate CPL measurements can be affected by linear-polarization artifacts originating from the sample, which can be converted into apparent CPL by birefringence in the detection path~\cite{Di_bari_CPL_method}. To distinguish genuine circular polarization from spurious contributions, we thus perform measurements at multiple metasurface orientations around the optical axis. The photoluminescence intensity remains largely unchanged upon rotation (Figure~\ref{fig:3}d). The measured dissymmetry factor remains consistent across orientations for most disk diameters, but variations appear close to resonance, particularly for slightly smaller disks (Figure~\ref{fig:3}e). These variations coincide with the emergence of linear polarization (Figure~\ref{fig:3}f) with its angle following sample rotation (Figure~\ref{fig:3}g), indicating that the linear component originates from the metasurface itself. We attribute this linear polarization to a slight fabrication-induced anisotropy of the metasurfaces, which breaks the nominal fourfold symmetry of the array and becomes relevant close to resonance. We show chiral brightness before averaging over sample orientations, together with the linear-polarization angle relative to the laboratory frame, in Supplementary Section~S3. These observations highlight the importance of full-Stokes analysis and sample rotation to identify polarization artifacts in CPL measurements with nanostructures.

\subsection*{Dominant role of directionality}
Polarization-sensitive measurements are typically performed with low-numerical-aperture (NA) objectives because higher-NA objectives introduce polarization distortions at high angles. The drawback is that a low-NA objective collects only a limited angular range and therefore fewer photons. A metasurface can redistribute a larger fraction of the circularly polarized emission into this low-NA collection cone, enhancing the detected intensity without adding polarization artifacts. To evaluate the extent of this contribution, we investigate the angular emission patterns of the metasurfaces using back-focal-plane (BFP) imaging, which maps the wavevector distribution of the emitted photoluminescence (see Methods). 

\begin{figure}
    \centering
    \includegraphics[width=\linewidth]{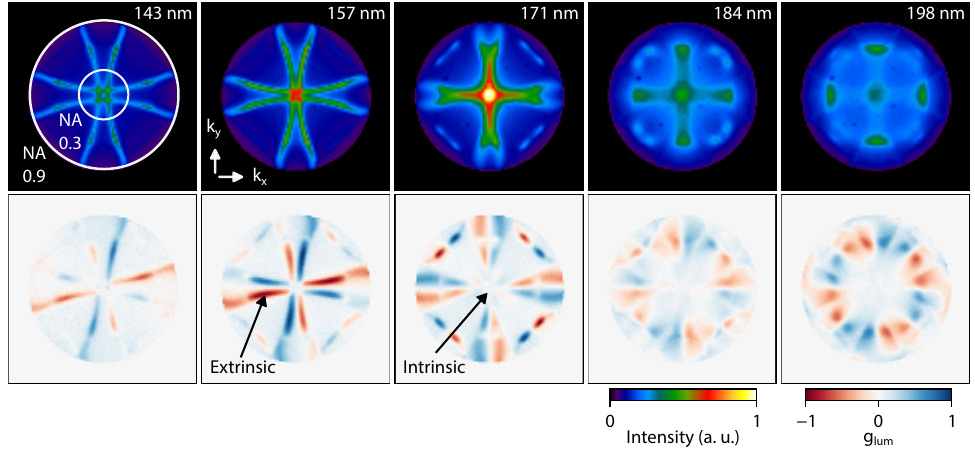}
    \caption{\textbf{Directional emission and separation of intrinsic and extrinsic circular polarization.}
    Back-focal-plane images for metasurfaces with different disk diameters, corresponding to the chiral-brightness enhancement measurements in Figure~\ref{fig:3}a. Top: intensity radiation patterns. The outer circle in the left panel indicates the numerical aperture of the objective used to record the BFP images (NA = 0.9), while the inner circle marks the numerical aperture used in polarization waveform measurements (NA = 0.3). Bottom: corresponding dissymmetry-factor maps revealing high circular polarization of extrinsic origin for several metasurfaces, in contrast to the intrinsic molecular polarization at low emission angles.}
    \label{fig:4}
\end{figure}

First, we focus on intensity BFP patterns for increasing disk diameters (Figure~\ref{fig:4}, top). For the smaller disk diameters, the radiation pattern is dominated by diffraction features associated with the periodic array. As the disk diameter increases, radiation patterns reflect the combination of lattice diffraction and single-particle resonances. The array with the strongest chiral brightness enhancement in Figure~\ref{fig:3}a, corresponding to a disk diameter of 171~nm, exhibits a bright central feature in the BFP image, indicating efficient out-of-plane emission and therefore improved collection with a low-NA detection objective. More generally, the evolution of the BFP patterns shows that the detected signal depends on the collection NA because the metasurfaces modify the angular emission pattern. Throughout this work, we acquired the polarization waveform measurements with an objective with a lower NA = 0.3, indicated by the inner circle inside the higher NA used for BFP.

Polarization-resolved analysis of the BFP images further reveals strongly directional circular-polarization contrast at low angles and the presence of local dissymmetry factors approaching unity in specific angular regions (Figure~\ref{fig:4}, bottom, and extended set of diameters in Supplementary Section~S4). Such lobes correspond to extrinsic circular-polarization contrast generated by achiral metasurfaces, as previously observed for achiral emitters
~\cite{han2025_extrinsic}. These oppositely polarized lobes at oblique emission angles, possessing high extrinsic polarization, should ideally cancel out in a non-angle-resolved CPL measurement within the NA cone. Critically for chiral sensing, imperfect cancellation could strongly affect the measured circular polarization if misalignment causes the lobes to fall asymmetrically within the collection NA. The potential for polarization artifacts is most evident in the BFP patterns for the second array in Figure~\ref{fig:4}, where the overlap of the highly polarized extrinsic lobes with the collection NA coincides with the larger uncertainty observed in the polarization-waveform-based measurements in Figure~\ref{fig:3}a. For larger disk diameters, the extrinsic lobes move outward to higher emission angles. The central collection region then clears and becomes largely free of extrinsic circular polarization, allowing the retrieval of the weaker intrinsic polarization originating from the chiral molecules. The directional emission of circularly polarized luminescence of intrinsic origin is therefore responsible for the robust enhancement of chiral brightness with metasurfaces.

\begin{figure}
    \centering
    \includegraphics[width=0.85\linewidth]{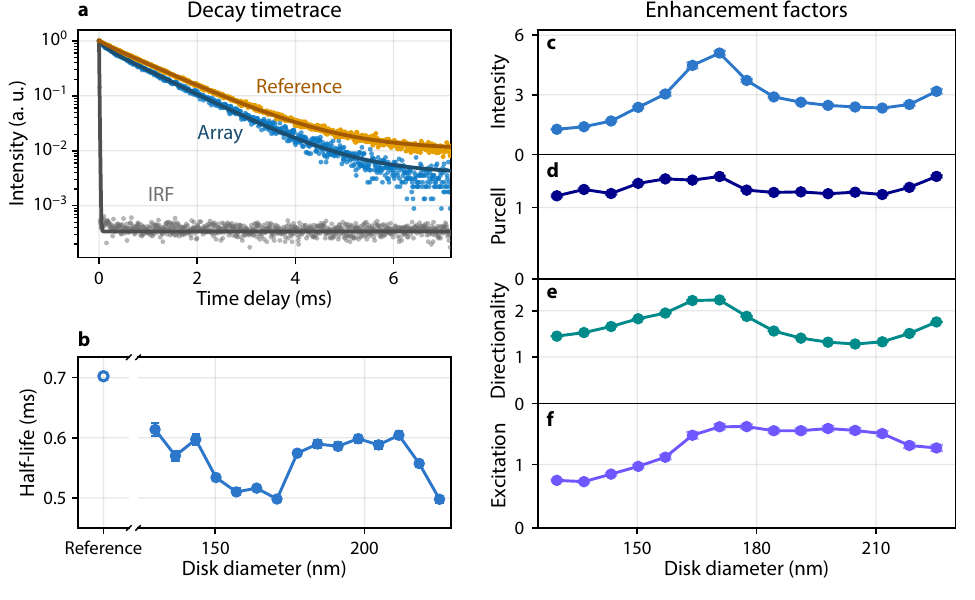}
    \caption{\textbf{Lifetime and decomposition of the photoluminescence enhancement.}
    (a) Photoluminescence decay traces for the reference film and for emitters on the metasurface, with bi-exponential fits and the instrument response function (IRF). The array has a disk diameter of 171~nm.
    (b) Photoluminescence half-life as a function of disk diameter. The observed shortening of the lifetime relative to the reference indicates an increase in the photoluminescence decay rate.
    (c) Total detected intensity enhancement as a function of disk diameter, as previously shown in Figure~\ref{fig:3}a.
    (d) Upper bound of the Purcell-related enhancement factor derived from the inverse photoluminescence half-life.
    (e) Directionality enhancement extracted from the BFP images as the ratio of the average emission intensity within the numerical aperture used for the polarization-resolved measurements to the average emission intensity over the full BFP image, as defined in Methods.
    (f) Estimated excitation enhancement obtained by dividing the total intensity enhancement by the lifetime-derived Purcell-related factor and the directionality contribution.
    For all plots, the disk height is 135~nm and the array pitch is 374~nm.}
    
    \label{fig:5}
\end{figure}

While BFP imaging identifies directionality as a major source of intensity enhancement, resonant metasurfaces can also modify the emission dynamics through the Purcell effect to increase quantum yield. To assess its contribution, we finally measure the photoluminescence lifetime for emitters on a metasurface and for the reference film (Figure~\ref{fig:5}a). We fit the decay curves with a bi-exponential model to extract the effective half-life, with fit parameters and the full modulation waveform given in Supplementary Section~S5. The lifetime, $\tau$, is shortened across the metasurface series for different disk diameters (Figure~\ref{fig:5}b), indicating an increase in the total decay rate.

To quantify the relative importance of the three intensity enhancement mechanisms, we decompose the measured intensity enhancement into its Purcell, collection efficiency, and excitation contributions. We estimate the Purcell enhancement factor using the ratio of the inverse lifetimes measured on the metasurface and the reference, $F_\mathrm{P}^{\mathrm{max}}=\frac{\tau_{\mathrm{ref}}}{\tau_{\mathrm{array}}}$. The quantum yield of the chiral complexes in solution is high and known to be close to 50\%~\cite{Pal_emitters}. As the reference quantum yield of these emitters in the polymer matrix is unknown, our Purcell enhancement factor represents an upper bound on the quantum yield enhancement assuming the lifetime shortening is predominantly radiative. As the values of this upper limit for the Purcell contribution are close to unity, the quantum efficiency enhancement in our intensity measurements is small. We also calculate the collection efficiency enhancement from BFP images as the ratio of emission collected within the NA used for polarization waveforms to the total measured emission over the full NA in BFP patterns. We then infer the excitation enhancement by dividing the total intensity enhancement by the product of the Purcell and collection efficiency factors. All three mechanisms contribute to the maximum intensity enhancement (Figure~\ref{fig:5}c--f). Directionality dominates, while the upper bound of the Purcell contribution is smaller. The excitation enhancement also plays an important role, with a magnitude that depends on disk diameter.

\section*{Conclusion}

We have demonstrated robust enhancement of the detected chiral brightness of chiral europium molecular complexes using silicon metasurfaces. The chiral-brightness enhancement, which determines the achievable sensitivity by combining luminescence intensity and the dissymmetry factor, reaches 5.5-fold for chiral emitters in a thin polymer film. In contrast, other metasurface geometries enhanced photoluminescence while suppressing the detected circular polarization of molecular origin, demonstrating that intensity enhancement alone is insufficient for chiral sensing. Our results also highlight the importance of identifying polarization artifacts in nanophotonic chiral sensing. Full-Stokes polarimetry using photon time-tagging and polarization waveform analysis allowed us to measure both circular and linear polarization. This approach revealed linear polarization associated with metasurface imperfections, which can introduce spurious contributions to the measured luminescence dissymmetry factor. Averaging over metasurface orientations reduced these artifacts, while measurements of opposite enantiomers confirmed the molecular origin of the detected CPL.

We identified improved collection efficiency as the dominant mechanism for the photoluminescence intensity enhancement, complemented by excitation enhancement and a smaller lifetime shortening. Polarization-resolved back-focal-plane imaging proved that directional emission serves a dual purpose in CPL-based chiral sensing: it concentrates molecular luminescence within the collection cone while excluding the detection of strong extrinsic circular polarization at higher emission angles. Although these extrinsic contributions cancel under ideal symmetry conditions, asymmetric collection due to misalignment may introduce spurious polarization.
The best-performing metasurfaces therefore enhance chiral brightness while minimizing polarization artifacts in the collected signal; combining polarimetry, sample rotation, and polarization-resolved angular imaging helps recognize and assess such artifacts.
These findings underscore a general design principle for nanophotonic chiral sensing: optimizing the angular response of the sensor for both signal intensity and polarization is essential to achieve high sensitivity without compromising measurement reliability.

Building on the demonstrated enhancement of chiral brightness, our findings pave the way for more sensitive and robust metasurface-enhanced luminescence-based detection of small chiral analyte volumes, for which absorption-based chiroptical signals are too weak. Importantly, our measured enhancement reflects the response of a spatially distributed ensemble of randomly oriented molecules, rather than the maximum enhancement of an optimally coupled single chiral emitter. 
Higher chiral brightness enhancements may be reached through positioning in tailored nanophotonic structures, bringing chiral sensing closer to detecting individual chiral nanoparticles and ultimately single chiral molecules. 

\section*{Methods}

\subsection*{Polarization-modulated microscopy}

We performed Stokes luminescence polarimetry over microscopic areas in transmission geometry using a straight optical path to minimize polarization artifacts from reflective optical elements such as dichroics or beam splitters~\cite{cohen_dichoric}. To excite the CPL of chiral Eu complexes, we employed a laser diode at 407~nm (Thorlabs DL5146-101S) in a temperature-controlled mount (Thorlabs LDM9T/M), driven at a current of 40~mA. Using neutral-density filters, we attenuated the laser power to 5~$\mu$W as measured before the objective entrance aperture. The beam was spatially filtered and expanded using two lenses with focal lengths of 40 and 100 mm and a 30-$\mu$m pinhole. Spectral cleaning of the laser was performed with a bandpass filter at 410 nm with a 10-nm bandwidth (Thorlabs FBH410-10).

To minimize photo-selection effects, the linear polarization of the excitation laser was continuously scrambled to give, on average, nearly unpolarized light using a half-wave plate (Thorlabs AHWP10M-580) rotating at 0.6~Hz. The beam was focused with a 4$\times$ semi-apochromat polarization objective (Olympus  UPLFLN4XP, NA = 0.13) onto the sample, which was mounted on an XYZ piezo-motorized stage (Precibeo GO XYZ). The emitted photoluminescence was collected with a 10$\times$ polarization objective (Nikon TU Plan Fluor EPI Pol, MUE13100, NA = 0.3).

To analyze the emitted light, we performed polarization modulation using two photoelastic modulators (PEMs): first, a Hinds Instruments PEM-100 with a nominal frequency of 20~kHz and a retardation amplitude of $0.167\lambda$, followed by a Hinds Instruments PEM-200 with a nominal frequency of 47~kHz and a retardation amplitude of $0.305\lambda$. These retardance amplitudes were chosen to maximize the modulation of the circular polarization. The transmitted polarization was analyzed with a Glan--Thompson polarizer (Thorlabs GTH10M-A) at a fixed angle, chosen to minimize reflections. After isolating the Eu$^{3+}$ emission line of interest with a bandpass filter centered at 590~nm with a 10-nm bandwidth (Thorlabs FBH590-10), light was focused onto a single-photon avalanche diode (Laser Components COUNT SPAD) with an active-area diameter of 100~$\mu$m and a dark-count rate of 7~counts/s using an achromat with a 200-mm focal length. 

The detector generates one electrical pulse for every detected photon. These pulses were time-tagged with 8.9~ns resolution using the counting module of a Zurich Instruments UHFLI 600~MHz lock-in amplifier; for processing, the time-tags were binned into 89-ns-wide bins. The reference signals of the two PEMs were time-tagged simultaneously on separate channels of the same instrument. The relative phase delay between the detected photon events and the PEM reference signals was used to construct a two-dimensional modulation waveform. This histogram of all photon detection events accumulated over many modulation cycles for different polarization configurations was then fitted to extract the full Stokes vector.

To reduce the possible impact of photobleaching on the measured intensity and polarization modifications, the sample was continuously scanned over a $20 \times 20~\mu\mathrm{m}^2$ area during the measurements, thereby exposing a fresh part of the metasurface. The metasurface arrays were $30 \times 30~\mu\mathrm{m}^2$. Reference measurements were performed on the coated glass substrate adjacent to the metasurface using the same scanning parameters; for all data sets, four separate reference measurements were recorded and averaged. Acquiring a polarization waveform for a single metasurface took 105~s. The example two-dimensional waveform for a Eu-L1 film on glass in Figure~\ref{fig:2} was recorded with an extended acquisition time of 7244~s to clearly visualize the polarization modulation for illustration purposes only.

To correct for linear-polarization artifacts, measurements were performed at four nominal metasurface orientations ($0$, $45$, $90$, and $135^{\circ}$). The sample was manually rotated in its holder and its orientation was determined from the positions of markers on the sample. For each orientation, the scan axes of the translation stage were adjusted to remain aligned with the same metasurface axes as in the initial measurement. The reported values in Figure~\ref{fig:3}a are the normalized average of the four measurements in Figure~\ref{fig:3}d--f, and the uncertainties represent their standard deviations.

\subsection*{Back-focal-plane imaging}

BFP patterns were recorded using the same excitation configuration as for PEM-based Stokes polarimetry. The collection objective was replaced by an objective with higher numerical aperture (Nikon Fluor Epi Pol 100$\times$, MUE13900, NA = 0.9) to characterize a larger angular range. Achromatic relay lenses were used to project an image of the BFP inside the objective onto an Andor Newton 970 EMCCD camera.
To achieve slower polarization modulation for BFP measurements compatible with the camera acquisition times, we used a temperature-stabilized liquid-crystal variable retarder (Meadowlark high-speed LCVR) modulated between $-\lambda/4$ and $+\lambda/4$ retardance, in combination with a Wollaston prism (Thorlabs WPM10) to split the two circular polarization images into separate areas of the same camera sensor. Each BFP measurement comprised 200 images acquired with an individual integration time of 2~s, alternating between left- and right-handed circular polarization after each image.

We corrected the BFP images for apodization by multiplying the background-subtracted intensity of each pixel by $\cos\theta$, where $\theta$ is the emission angle corresponding to that pixel~\cite{Curto2013}.
This correction was performed before the dissymmetry factor calculation. For polarization-resolved BFP images, we applied a mask to remove pixels outside the numerical aperture with near-zero counts and therefore unreliable dissymmetry factors. We combined the two polarization channels by spatially overlapping the patterns to calculate $g_\mathrm{lum}$. 

We quantified the redistribution of the emission into the collection cone of the PEM-based Stokes polarimetry measurements directly from the apodization-corrected BFP images acquired with higher numerical aperture. For each image, we calculated the fraction of the measured emission contained within $\mathrm{NA}=0.3$ as 
\begin{equation} f_{0.3} = \frac{\displaystyle\sum_{p \in \mathcal{P}_{0.3}} I^{\mathrm{corr}}_{p}} {\displaystyle\sum_{p \in \mathcal{P}_{0.9}} I^{\mathrm{corr}}_{p}}, 
\label{eq:bfp_collected_fraction} 
\end{equation} 
where $I^{\mathrm{corr}}_{p}$ is the background-subtracted, apodization-corrected intensity recorded by camera pixel $p$, and $\mathcal{P}_{0.3}$ and $\mathcal{P}_{0.9}$ denote the sets of pixels within $\mathrm{NA}=0.3$ and $\mathrm{NA}=0.9$, respectively. The directionality enhancement is then defined relative to the reference film as 
$\eta_{\mathrm{dir}} = f_{0.3}^{\mathrm{meta}}/f_{0.3}^{\mathrm{ref}}$, 
where the superscripts denote the metasurface and reference film measurements. Thus, $\eta_{\mathrm{dir}}>1$ indicates that the metasurface redirects a larger fraction of the emission into the $\mathrm{NA}=0.3$ collection cone. Because the BFP measurements are limited to $\mathrm{NA}=0.9$, this quantity describes angular redistribution within the experimentally accessible collection range.

\subsection*{Lifetime measurements}

To determine the luminescence lifetime, the excitation laser diode intensity was electrically modulated at 70~Hz with a 50\% duty cycle directly through its driver. The decay signal was recorded using waveform analysis by constructing histograms of detected photon counts at different delays relative to the laser modulation, analogous to the polarization waveform measurements. No explicit deconvolution with the instrument response function (IRF) was applied. The decay traces were fitted with a bi-exponential model, and the resulting decay constants were combined into the reported effective half-life.

\subsection*{Fabrication}

The crystalline silicon metasurfaces were fabricated starting from a 220-nm silicon-on-insulator substrate. The device layer was thinned to be slightly thicker than the final disk height using reactive-ion etching (RIE) with a CF$_4$/SF$_6$/H$_2$ gas mixture. Electron-beam lithography was performed using 200~nm of ARP6200.09 resist and a 50~kV acceleration voltage (Raith Voyager). Proximity-effect correction was applied using Beamfox. A 30-nm-thick chromium layer was deposited using electron-beam evaporation and was subsequently lifted off. The resulting pattern was partially etched into the silicon device layer by RIE using a CHF$_3$/SF$_6$ gas mixture, leaving a 15-nm-thick silicon layer connecting the disks. The remaining chromium mask was removed using a selective wet etch (Transene chromium etchant 1020). The disk diameters were measured using scanning electron microscopy at this step for small areas of selected metasurfaces to take advantage of the conductive substrate before transfer to the final non-conductive substrate.

We transferred these crystalline silicon metasurfaces to a transparent glass substrate using microtransfer printing~\cite{uTP_review, thesis_stijn}. A coupon encompassing six copies of the full metasurface diameter sweep was defined by optical lithography (Supplementary Section~S6). The silicon device layer and the 2-$\mu\mathrm{m}$-thick buried oxide outside the coupon were removed by RIE, exposing the bulk silicon substrate. A thick photoresist layer was subsequently spin-cast and patterned to form supporting pillars connected to the coupon by narrow resist tethers. This structure mechanically supported the coupon while providing lateral access to the buried oxide, which was then removed using 40\% hydrofluoric acid. The released silicon coupon containing the metasurfaces consequently remained suspended by the resist tethers. A polydimethylsiloxane (PDMS) stamp was brought into contact with the suspended coupon and rapidly retracted to fracture the resist tethers and retrieve the coupon from the source substrate. The stamp was then brought into contact with a glass coverslip (Menzel Gläser, \#1) and peeled away, leaving the metasurface-containing coupon on the glass surface. The remaining photoresist was removed with acetone, and a final unmasked RIE step removed the residual silicon layer connecting the disks. This final etch isolated the individual resonators and reduced the device layer to the target disk height. The radius of the disks did not change in this final step, as confirmed by a second scanning electron microscopy image after the optical measurements. 

To deposit the chiral molecules, a chiral europium macrocyclic complex previously reported as Eu-L1~\cite{Pal_emitters} and PMMA with a molecular weight of 15000 g/mol were dissolved in dichloromethane. The resulting solution contained 650~$\mu$M Eu-L1 relative to PMMA and was spin-cast onto the metasurfaces at 8000 rpm. We determined a film thickness of approximately 250~nm by scratching the film and measuring the step with a profilometer (Veeco Dektak 150).

\backmatter

\bmhead{Supplementary Information}
The Supplementary Information contains the following sections: metasurface reflectance spectra; analytical model used to fit two-dimensional polarization waveforms; polarization data before rotational averaging; complete set of polarization-resolved BFP images; photoluminescence lifetime analysis including fitted biexponential amplitudes and decay constants; and coupons for microtransfer printing of metasurfaces.

\bmhead{Acknowledgements} This work was financially supported by the European Research Council (ERC) under the European Union’s Horizon 2020 Research and Innovation program (grant agreement 948804, CHANSON) and the Special Research Fund of Ghent University through BOF Starting Grant BOF/STA/202202/012. 
\bmhead*{Author contributions} T.T.C.S. fabricated the metasurfaces, constructed the setup, performed the microscopic measurements, analyzed the data, and wrote the manuscript. A.K. and R.P. synthesized and characterized the chiral europium complexes in bulk. A.G.C. conceived and supervised the project. All authors discussed the results and contributed to the manuscript. 
\bmhead{Competing interests} The authors declare no competing interests. 
\bmhead{Data availability} The data that support the findings of this study are available from the corresponding author upon reasonable request.

\bigskip






\bibliography{ref}

\end{document}